\documentclass[jog]{igs}

\usepackage[utf8]{inputenc}
\usepackage{float}
\usepackage{graphicx}
\usepackage{siunitx}
\usepackage{makecell}

\begin{document}

\title[Measurement of the Firn Refractive Index Profile at Radio Frequencies]{Precision Measurements of the Firn Refractive Index Profile at Radio Frequencies near Summit Station, Greenland}

\author[Agarwal and others]{
S.~Agarwal$^{1}$,
J.~A.~Aguilar$^{2}$,
N.~Alden$^{3}$,
S.~Ali$^{1}$,
P.~Allison$^{4}$,
M.~Betts$^{5,6}$,
D.~Besson$^{1}$,
A.~Bishop$^{7}$,
O.~Botner$^{8}$,
M.~Boucher$^{3}$,
S.~Bouma$^{9}$,
S.~Buitink$^{10,11}$,
R.~Camphyn$^{2}$,
J.~Chan$^{7}$,
S.~Chiche$^{2}$,
B.~A.~Clark$^{12}$,
K.~Couberly$^{1}$,
D.~Dakroub$^{1}$,
K.~D.~de Vries$^{13}$,
C.~Deaconu$^{3}$,
P.~Giri$^{14}$,
C.~Glaser$^{8,15,23}$,
H.~Gui$^{4}$,
A.~Hallgren$^{8}$,
J.~C.~Hanson$^{16}$,
K.~Helbing$^{17}$,
B.~Hendricks$^{5,18}$,
J.~Henrichs$^{19,9}$,
N.~Heyer$^{8}$\thanks{Corresponding Author e-mail: nils.heyer@physics.uu.se, authors@rno-g.org},
C.~Hornhuber$^{1}$,
E.~Huesca Santiago$^{19}$,
K.~Hughes$^{4}$,
A.~Jaitly$^{19,9}$,
A.~Karle$^{7}$,
J.~L.~Kelley$^{7}$,
J.~Nuckles$^{7}$,
C.~Kopper$^{9}$,
M.~Korntheuer$^{2,13}$,
M.~Kowalski$^{19,20}$,
I.~Kravchenko$^{14}$,
R.~Krebs$^{5,18}$,
M.~Kugelmeier$^{7}$,
D.~Kullgren$^{5,18}$,
A.~Kyriacou$^{2}$,
C.~Lagunas Gualda$^{9,19}$,
R.~Lahmann$^{9}$,
C.-H. Liu$^{14}$,
Y.~Liu$^{4}$,
M.~J.~Marsee$^{21}$,
C.~McGinley$^{1}$,
C.~McLennan$^{1}$,
R.~Moser$^{1}$,
K.~Mulrey$^{11}$,
M.~Muzio$^{7}$,
A.~Nelles$^{19,9}$,
A.~Novikov$^{22}$,
A.~Nozdrina$^{4}$,
E.~Oberla$^{3}$,
N.~Punsuebsay$^{22}$,
M.~Ravn$^{8}$,
R.~Reimann$^{15,23}$,
Z.~Riesen$^{4}$,
A.~Rifaie$^{17}$,
D.~Ryckbosch$^{24}$,
Y.~Schaper$^{15,23}$,
F.~Schl{\"u}ter$^{2,15}$,
O.~Scholten$^{13,25}$,
P.~Schriefer$^{9}$,
D.~Seckel$^{22}$,
M.~F.~H.~Seikh$^{1}$,
Z.~S.~Selcuk$^{19,9}$,
G.~Singh$^{2}$,
J.~Stachurska$^{24}$,
J.~Stoffels$^{13}$,
S.~Toscano$^{2}$,
D.~Tosi$^{7}$,
J.~Tutt$^{6}$,
N.~van Eijndhoven$^{13}$,
A.~G.~Vieregg$^{3}$,
A.~Vijai$^{12}$,
H.~Warnhofer$^{19,9}$,
N.~Weitkemper$^{15,23}$,
C.~Welling$^{5,6}$,
D.~R.~Williams$^{21}$,
P.~Windischhofer$^{19}$,
S.~Wissel$^{5,6}$,
A.~Zink$^{9}$,
}
\affiliation{
$^{1}$  University of Kansas, Dept.\ of Physics and Astronomy, Lawrence, KS 66045, USA  \\
$^{2}$  Universit\'e Libre de Bruxelles, Science Faculty CP230, B-1050 Brussels, Belgium  \\
$^{3}$  Dept.\ of Physics, Dept.\ of Astronomy \& Astrophysics, Enrico Fermi Inst., Kavli Inst.\ for Cosmological Physics, University of Chicago, Chicago, IL 60637, USA  \\
$^{4}$  Dept.\ of Physics, Center for Cosmology and AstroParticle Physics, Ohio State University, Columbus, OH 43210, USA  \\
$^{5}$  Dept.\ of Physics, Pennsylvania State University, University Park, PA 16802, USA  \\
$^{6}$  Dept.\ of Astronomy and Astrophysics, Pennsylvania State University, University Park, PA 16802, USA  \\
$^{7}$  Wisconsin IceCube Particle Astrophysics Center (WIPAC) and Dept.\ of Physics, University of Wisconsin-Madison, Madison, WI 53703,  USA  \\
$^{8}$  Uppsala University, Dept.\ of Physics and Astronomy, Uppsala, SE-752 37, Sweden  \\
$^{9}$  Erlangen Centre for Astroparticle Physics (ECAP), Friedrich-Alexander-University Erlangen-N\"urnberg, 91058 Erlangen, Germany  \\
$^{10}$  Vrije Universiteit Brussel, Astrophysical Institute, Pleinlaan 2, 1050 Brussels, Belgium  \\
$^{11}$  Dept.\ of Astrophysics/IMAPP, Radboud University, PO Box 9010, 6500 GL, The Netherlands  \\
$^{12}$  Dept.\ of Physics, University of Maryland, College Park, MD 20742, USA  \\
$^{13}$  Vrije Universiteit Brussel, Dienst ELEM, B-1050 Brussels, Belgium  \\
$^{14}$  Dept.\ of Physics and Astronomy, Univ.\ of Nebraska-Lincoln, NE, 68588, USA  \\
$^{15}$  Dept.\ of Physics, TU Dortmund University, Dortmund, Germany  \\
$^{16}$  Whittier College, Whittier, CA 90602, USA  \\
$^{17}$  Dept. of Physics, University of Wuppertal  D-42119 Wuppertal, Germany  \\
$^{18}$  Center for Multimessenger Astrophysics, Inst.\ of Gravitation and the Cosmos, Pennsylvania State University, University Park, PA 16802, USA  \\
$^{19}$  Deutsches Elektronen-Synchrotron DESY, Platanenallee 6, 15738 Zeuthen, Germany  \\
$^{20}$  Institut f\"ur Physik, Humboldt-Universit\"at zu Berlin, 12489 Berlin, Germany  \\
$^{21}$  Dept.\ of Physics and Astronomy, University of Alabama, Tuscaloosa, AL 35487, USA  \\
$^{22}$  Dept.\ of Physics and Astronomy, University of Delaware, Newark, DE 19716, USA  \\
$^{23}$  Lamarr Institute for Machine Learning and Artificial Intelligence, Dortmund, Germany  \\
$^{24}$  Ghent University, Dept.\ of Physics and Astronomy, B-9000 Gent, Belgium  \\
$^{25}$  Kapteyn Institute, University of Groningen, PO Box 800, 9700 AV, The Netherlands  \\
}

\begin{frontmatter}

\maketitle

\begin{abstract}
We present a measurement of the refractive index profile of firn near Summit Station, the site of the Radio Neutrino Observatory in Greenland (RNO-G). The measurement was performed via a novel method of co-lowering antenna pairs in neighboring boreholes and determining the absolute time-of-flight of a broadband radio pulse with sub-nanosecond precision. The refractive index profile was determined from these time-of-flight measurements without having to rely on density data. We measured the firn refractive index profile across several locations near Summit Station, different signal polarizations, and after one year of snow accumulation. From these findings, we derive a parametrized model of the firn refractive index which includes uncertainties. Furthermore, we determine the relation between refractive index and the firn density between \SI{200}{\kilo\gram / \meter \cubed} and \SI{917}{\kilo\gram / \meter \cubed}, finding small but significant deviations from a linear relationship. 
\end{abstract}
\end{frontmatter}

\section{Introduction} 
\label{sec:intro}

The Radio Neutrino Observatory in Greenland (RNO-G), currently under construction near Summit Station \citep{Aguilar_2021}, is designed to use glacial ice as a detector medium to measure ultra high energy (UHE) neutrinos in the \si{\exa\eV} range \citep{Barwick:2022vqt}. These neutrinos are ideal messenger particles to probe some of the most violent environments in the universe, like active galactic nuclei (AGN) or gamma-ray bursts (GRB) \citep{OLINTO2011231}. When a UHE neutrino interacts deep in the ice sheet, a nanosecond-scale radio flash is emitted from the secondary particle shower via a process called Askaryan emission \citep{Askaryan:1961,Askaryan1965CoherentRE}. Due to the long attenuation length in ice \citep{robin1969interpretation,barwick2005south, aguilar2022situ} these radio pulses can propagate for several kilometers and remain detectable near the surface of the glacier. Once completed, RNO-G will consist of 35 radio antenna clusters (stations), with 24 radio antennas each, spanning an area of roughly \SI{50}{km^2}. 

Measuring the firn refractive index profile in the radio frequency range with high accuracy is of crucial importance for current and future in-ice radio-based neutrino detectors. Large uncertainties in modeling the firn profile directly impact the expected sensitivity and reconstruction capabilities of these experiments (see e.g. \cite{rnog_direction, Heyer2026, ali2024modeling, ARA:2026ahm}). Current experiments have to rely on density data sets, which do not include uncertainties, to model the refractive index profile. The conversion from density to refractive index introduces an additional source of inaccuracy. The new measurement technique presented here addresses these issues and provides RNO-G, with an improved firn model which can be used as a basis for calibrating the full detector response. Due to the size of RNO-G, it is essential not only to accurately measure the refractive index profile at a given location but also to be able to reliably extrapolate it to other locations where antennas are deployed. Furthermore, RNO-G uses differently polarized antennas and will operate for more than a decade. Therefore, it is also important to investigate potential dependencies on the signal polarization and how the glacier evolves over time, as previous studies reported that seasonal variations can have an effect on the refractive index of the upper firn \citep{kyriacou2026seasonalvariationpolarice}.

\begin{figure}
  \centering
  \includegraphics[height=3.2in]{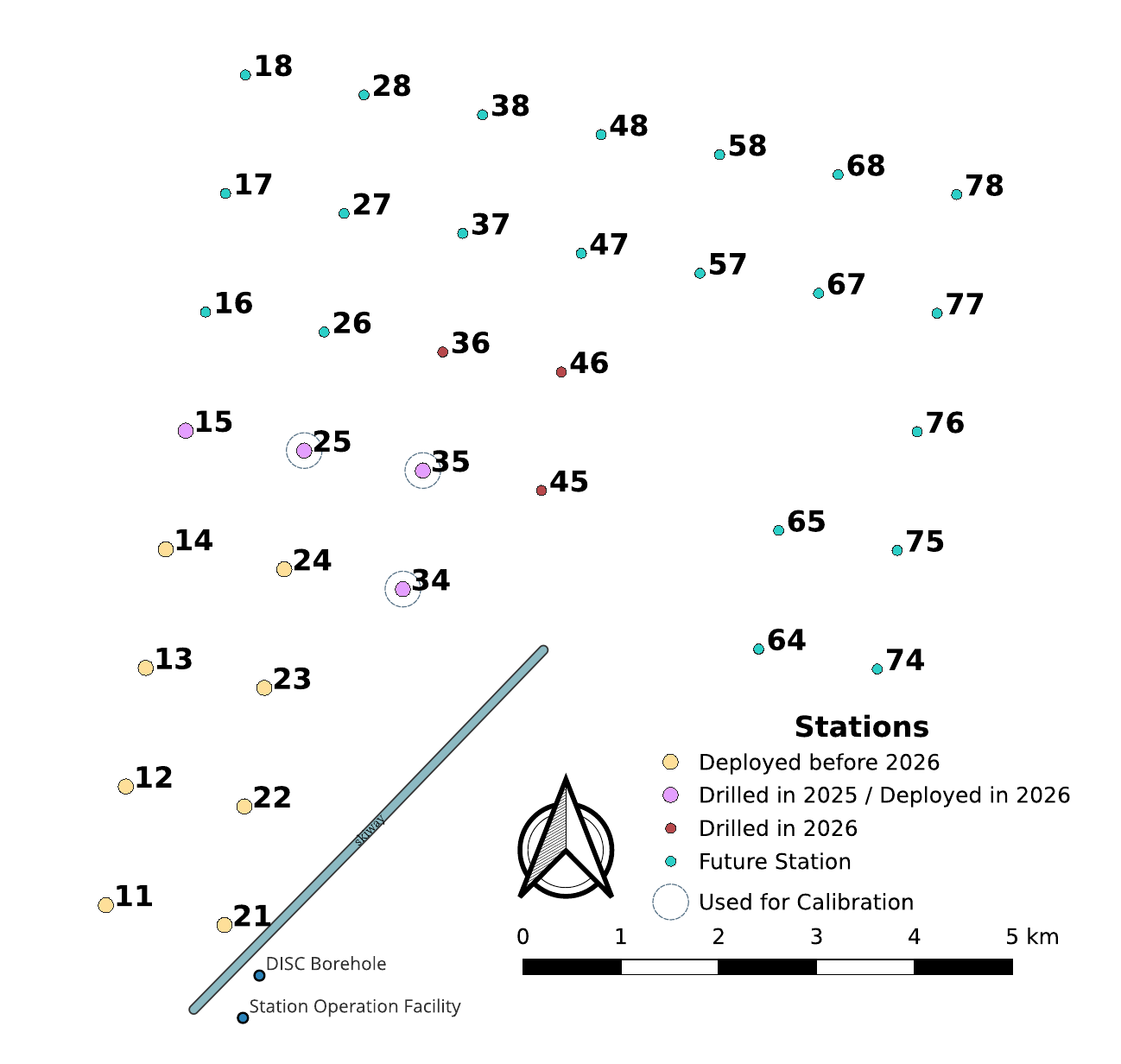}
  \caption{Station map of RNO-G. The holes drilled at sites 25, 34, and 35 were used for the measurements presented here. }
  \label{fig:birdeye}
\end{figure}

Understanding the glacial ice is of crucial importance for radio neutrino detectors. In particular, the changing index of refraction in the upper glacier affects the radio signals in a significant way as the medium turns from snow to firn and finally to solid ice. Applying Snell's law for a continuous medium to a pulse propagating at an angle upward to the surface (common for neutrino-induced radio signals) results in a downward bending of the ray trajectories. Due to this bending there is a conceptual `shadow zone' for every antenna position, from which this antenna should not receive radio signals. In reality, horizontal propagation has been shown to occur in the firn \citep{PhysRevD.98.043010,Barwick:2018rsp}. Furthermore, the snow-air-boundary reflects most of the relevant radio signals downwards. Consequently, most emitter/receiver geometries of radio antennas embedded in the firn will produce either no signals or a double pulse structure in the receiving antenna. In the double pulse structure, we refer to the first pulse as the `direct' pulse and the second as `refracted'/`reflected' pulse (the latter distinction depends on whether the pulse was reflected at the surface or bent downwards in the firn). The timing of both pulses depends on the emitter/receiver geometry and the refractive index of the firn. Knowledge of the depth-dependent refractive index profile at sub-percent precision is crucial for accurately predicting radio-signal propagation times. Precise timing predictions are, in turn, essential for distinguishing neutrino-induced signals from various backgrounds and thus directly affect the sensitivity of the experiment (see e.g., \citep{Agarwal_2026, Coleman}). Furthermore, once a neutrino detection has been confirmed, accurate timing information is critical for reconstructing the neutrino’s properties, including the interaction vertex position, energy, and arrival direction (see e.g. \citep{rnog_energy, rnog_direction, Heyer2026}).

Finally, an accurate understanding of the ice properties can also inform the decision on where to build future radio neutrino detectors and how to improve their design to better suit the natural environment they are situated in.

The glacier at Summit Station grows gradually, as there is an average of \SI{71\pm11}{\centi \meter} annual snow accumulation on site \citep{snow_height}. This accumulation is not regular; it varies from year to year, and within each year because the precipitation rate is seasonally dependent. Therefore, the snow accumulates in layers that push down on the previously accumulated layers, causing a gradual densification from soft snow at the surface (50--350\,\si{\kilo\gram\per\meter\cubed}) to solid ice (\SI{917}{\kilo\gram\per\meter\cubed}). The firn is the region between these extremes where the compactification has not yet reached the density of solid ice.

The fundamental relationship for the refractive index and the density of a solid is given by the Lorentz–Lorenz equation. A first order approximation suggests that the relation is nearly linear. However, this further assumes that the described medium is homogeneous. Natural firn is in many regards non-homogeneous, allowing for deviations from this linear approximation. Such non-homogeneities include the varying mixture of ice crystals with trapped air, various orientations of ice crystals, ice temperature, seasonal layers of deposited snow and ice, melting events creating reflective layers, as well as varying chemical depositions in the firn. Current refractive index models are based on parameterizations of density measurements at Summit Station, converted to refractive index using the Schytt relation \citep{schytt1958snow}:
\begin{equation}\label{eq:Schytt}
n(z) = 1 + \rho(z) \frac{s_\rho}{1000}
\end{equation}

Measurements for the slope of the equation suggest $s_\rho = \SI{0.851}{\meter \cubed \per \kilo\gram}$ \citep{Robin_1975} and later $s_\rho = \SI{0.845}{\meter \cubed \per \kilo\gram}$ \citep{KOVACS1995245}. The data for the result by \cite{Robin_1975} was taken on Devon Island in Canada and the data for the result by \cite{KOVACS1995245} was a combination of laboratory measurements and field data taken on the McMurdo Ice Shelf in Antarctica. Both sites vary considerably in their meteorological conditions to the peak of the Greenlandic ice sheet. Furthermore, their parameterizations of the relationship did not include uncertainty estimations on the published data or the fit parameters.

It is possible to account for the known properties of a heterogeneous mixture in the relationship of the refractive index and the density by calculating an effective refractive index \citep{LOOYENGA1965401}. This results in a convex function for the relationship between the effective refractive index and the density when applied to the air/ice mixture of the firn. This approach is further discussed and compared to laboratory measurements of firn in \citep{BOHLEBER201213}.

In the firn, the density increases exponentially with depth to first order and most previous parameterizations of the refractive index assume a single exponential relationship as seen in Eq. \ref{eq:simple}. 

\begin{equation}\label{eq:simple}
n(z) = A - B \cdot \exp{(-z/C)},
\end{equation}

where $n(z)$ is the refractive index as a function of depth $z$, and the constants $A$, $B$, and $C$ are fit parameters so the model aligns with the density-derived $n(z)$ data. For $z\gg C$, $n(z)$ approaches the bulk ice refractive index $A$. This parameter was also independently measured by the RNO-G collaboration for the Greenlandic ice sheet  as $A =1.778\pm0.006$ \citep{welling2024brief}.

The parameterization can be improved by allowing for two discrete transitions in the firn densification rate \citep{ali2024modeling}, resulting in the combination of three different exponential functions as seen in Eq. \ref{eq:simple} to parametrize each of the three layers:

\begin{equation}\label{eq:3stage}
n(z) =
\begin{cases}
\begin{aligned}
n_1(z) &= A_1 - B_1  \cdot \exp{(-z / C_1)}, & 0 \le z < z_1
\end{aligned} \\[1ex]
\begin{aligned}
n_2(z) &= A_2 - B_2  \cdot \exp{(-z / C_2) }, & z_1 \le z < z_2
\end{aligned} \\[1ex]
\begin{aligned}
n_3(z) &= A_3 - B_3  \cdot \exp{(-z / C_3) },  & z_2 \le z
\end{aligned}
\end{cases}
\end{equation}

As the bulk ice refractive index ($A_3$) is known, and enforcing continuity of the function as well as its first derivative leaves only 4 free parameters ($A_1$, $A_2$, $B_1$, $C_1$) in the fitting procedure. Ice density studies \citep{Herron1980FirnDA} suggest two transitions within the firn where the densification rate changes discretely. The first transitions occurs around \SI{550}{\kilo\gram\per\meter\cubed} while the second occurs around \SI{800}{\kilo\gram\per\meter\cubed}. Physically, these transitions describe stages of air entrapment during the densification process. Near Summit Station in Greenland, this corresponds to transition depths of $z_1 = \SI{14.9}{\meter}$ and $z_2 = \SI{80.5}{\meter}$.

In addition to the densification, such a gradual build up of the glacier means the ice also contains many impurities such as bubbles, ash layers, and various chemicals deposited from the atmosphere. However, most of these additional effects are negligible for radio based detectors due to the large wavelengths of the radio pulses compared to the small impurities.

After giving an INTRODUCTION into the glacial properties and their importance for RNO-G, we describe the measurement setup as well as the strategy to analyze the data in TIME-OF-FLIGHT METHOD. The results are displayed in TIME-OF-FLIGHT MEASUREMENTS including the considerations with respect to location, time and polarization as well as uncertainties and corrections. After that, the different REFRACTIVE INDEX MODEL parameterizations are shown as well as the REFRACTIVE INDEX - DENSITY RELATION. Finally, a CONCLUSION is drawn to summarize the findings in this contribution.

\section{Time-of-flight Method}

Summit Station is located near the top of the glacial ice sheet in the center of Greenland. The sites of the antennas stations are spaced by \SI{1.25}{\kilo\meter} on a square grid. A station includes three holes, drilled with a mechanical drill \citep{RIX_MULVANEY_HONG_ASHURST_2019,chan2026drillingradioneutrinoobservatory} to a depth of \SI{100}{\meter} with a diameter of \SI{\sim 28.5}{\centi\meter}, each housing several antennas once instrumented. The holes are organized on an equilateral triangle with a hole-centroid distance of \SI{\sim 20}{\meter}. Compared to the centroid, one hole faces directly South, while the other two face northeast and northwest. The holes at the sites 25, 35, and 34 (see Fig.~\ref{fig:birdeye}) were drilled in June 2025 and instrumented in August 2026, allowing us to use the empty holes during July of both years for calibration measurements. These sites had so far been undisturbed by human activity, allowing for a measurement of the ice under natural conditions. Only the drill was deployed at the sites before the measurements were taken. However, its effect on the firn density below \SI{3}{\meter} is assumed to be negligible.

\subsection{Data Collection}

\begin{figure}
  \centering
  \includegraphics[height=6.7in]{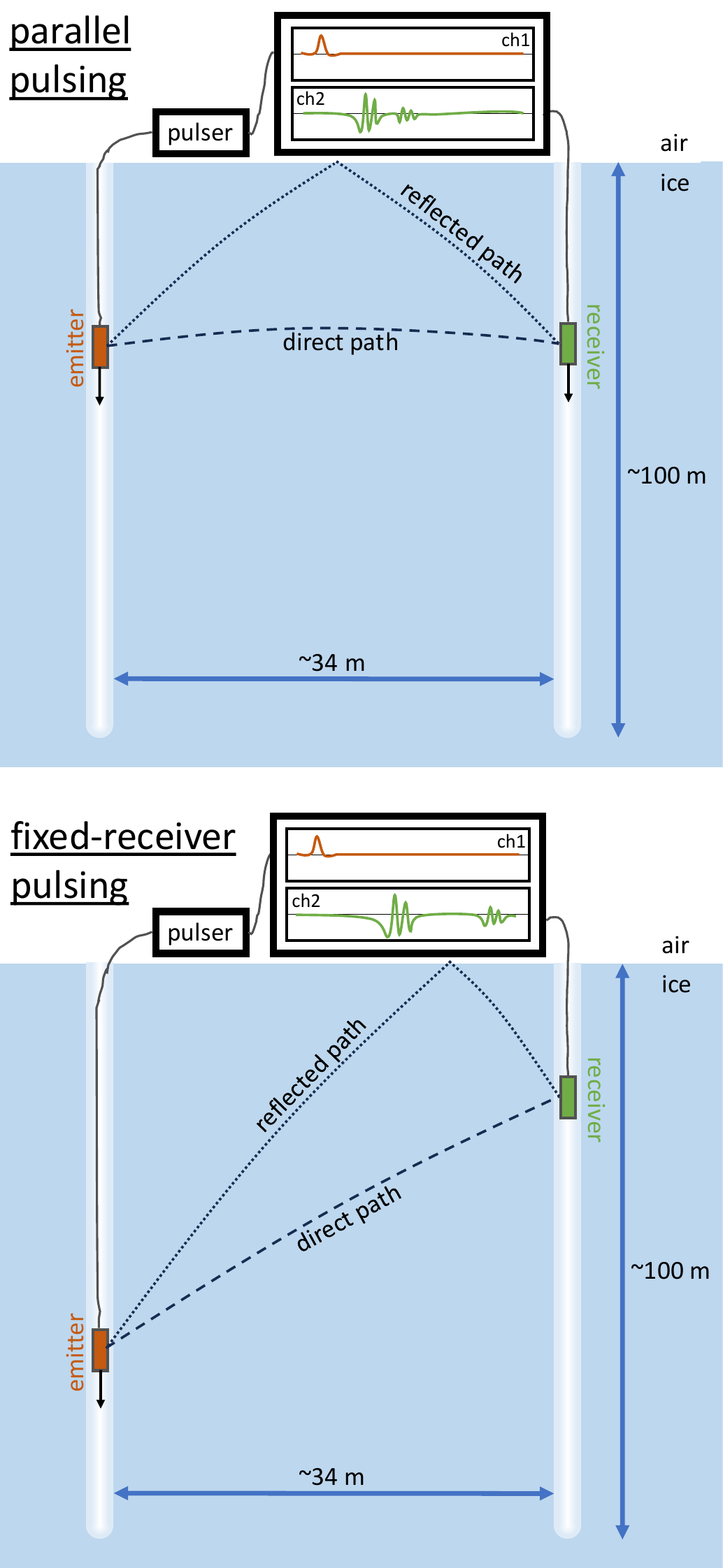}
  \caption{Top: Parallel pulsing, where both antennas were moved up/down simultaneously to create nearly horizontal pulse propagation of the direct pulse. Bottom: Fixed-receiver pulsing where the receiving antenna was static and the emitting antenna was moved up/down.}
  \label{fig:geom}
\end{figure}

For these  measurements, two identical radio antennas were placed at various depths in two of the empty holes. A short pulse of approximately \SI{1}{\nano \second} length was generated by a function generator and fed through a splitter directly into an oscilloscope (the `reference pulse') as well as into a coaxial cable ending at the emitting antenna. The receiving antenna, placed in the second hole, was also connected to a coaxial cable and connected to the same oscilloscope. The oscilloscope readout was triggered by the reference pulse. This setup allowed for an absolute timing measurement, as both the emitted pulse and the received pulse were recorded. This method is contrasted by previous studies where the refractive index profile was determined by the relative time delay between direct and reflected pulse. The time for a signal to propagate through the cables was determined before every measurement by exploiting the internal reflections of the setup. This is done by sending a pulse into an open-ended cable, which then reflects off the end and returns to the start. The time between the two pulses is then twice the cable propagation time. After considering all relevant cable delays, the remaining time delay is the time it took for the pulse to propagate from the emitting antenna to the receiving antenna. The antennas used for these measurements were the same as the science antennas used by the RNO-G experiment \citep{agarwal2025instrument}. Most of the measurements were performed using vertically polarized fat-dipole antennas, while one measurement was performed with horizontally polarized quad-slotted cylinder antennas. 

\begin{figure}
  \centering
  \includegraphics[height=3.7in]{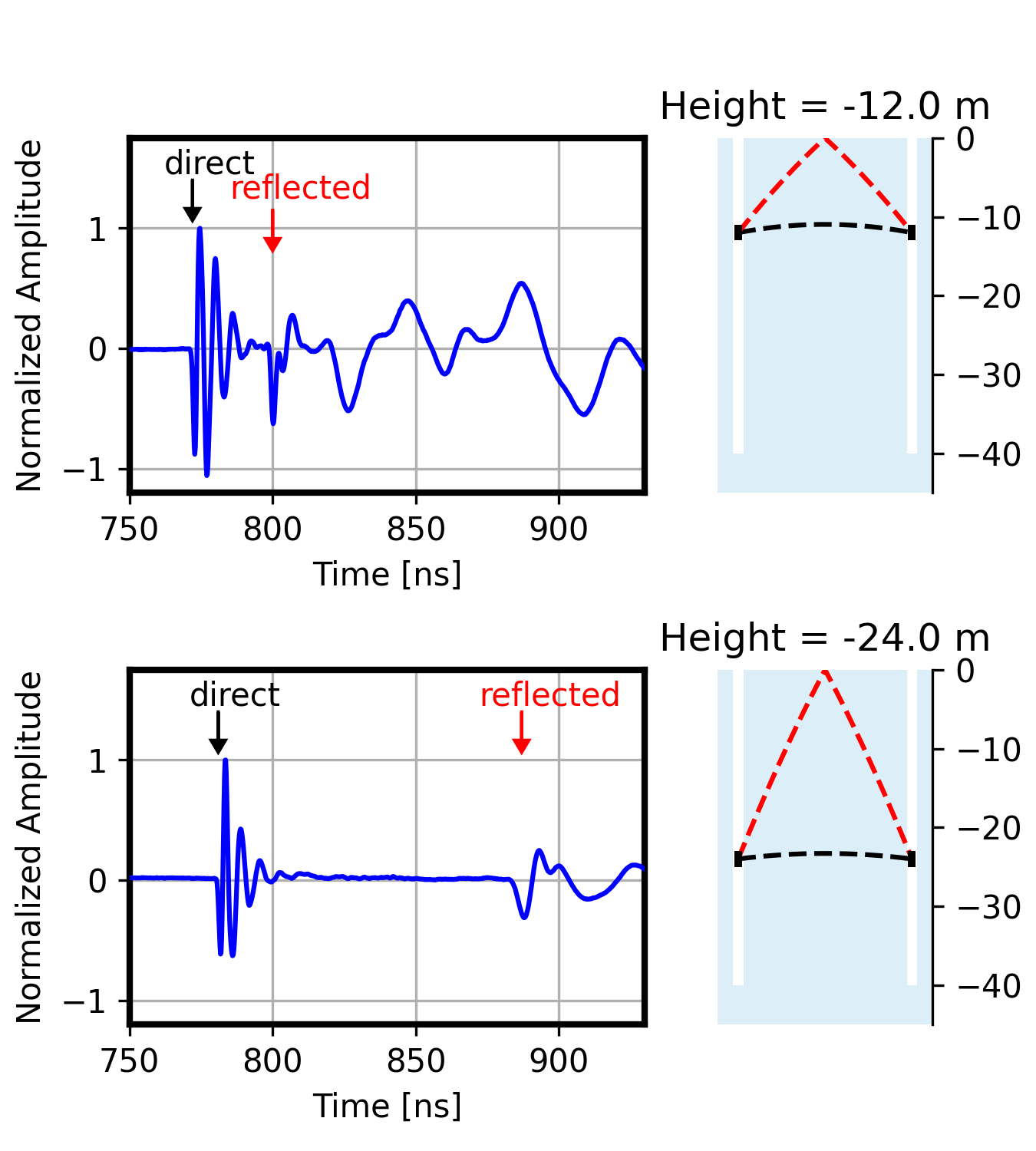}
  \caption{Top: Measured signal for parallel pulsing at antenna depths of \SI{12}{\meter} (top) and \SI{24}{\meter} (bottom). Both signals show the direct and reflected pulse with the expected increase in time delay for the reflected pulse at deeper depth. As it is an absolute timing measurement a small delay is visible between the arrival times of the direct pulse due to the increase in density.}
  \label{fig:example_pulse}
\end{figure}

Several measurement strategies were derived, making it possible to measure the refractive index and constrain a model parameterizing it. The first (parallel pulsing) places both the antennas at the same depths allowing for almost horizontal pulse propagation through the firn. This measurement was repeated several times at the same location to estimate the statistical uncertainty of the measurement. To test the consistency between different hole combinations at a single site as well as the consistency between various sites the measurement was repeated at several locations. It was also repeated in 2026 at site 34. The second strategy (fixed-receiver pulsing) places the receiving antenna at a fixed depth while varying the depth of the emitting antenna. This measurement was also repeated at several sites and the results were used to further constrain the firn models. The third strategy (offset pulsing) was almost identical to the parallel approach, but the receiver was \SI{1}{\meter} deeper in its respective borehole than the emitter for all depths. To find the precise starting time of the measured pulses, an additional measurement was taken where the antennas were set up above the ice surface where the distance of \SI{33.93\pm 0.02}{\meter} and refractive index of the air (1.000214) are well known. 
For every depth the oscilloscope averaged 1000 pulses and saved the resulting signal to increase the signal-to-noise ratio. We summarize all measurements in Tab. \ref{tab:measurements}.

The location of all the hole centers were measured via GPS with an accuracy of \SI{\pm 2}{\centi\meter}. As the drill does not produce perfectly vertical holes, an additional depth-dependent uncertainty of order $\mathcal{O}(30\,\si{\centi\meter})$ was introduced for the horizontal distance between the antennas. This was estimated from the drill itself, which was equipped with a gyroscope allowing us to measure the deviation from the vertical axis. However, this measurement is not sensitive to the azimuthal angle, and can therefore only be used for estimating the uncertainty but not for calibrating out the effect. The absolute tilt was measured individually per hole and included in the uncertainty estimation. The depth of the antennas was determined with a measuring tape to an accuracy of \SI{\pm 5}{\centi\meter}.

\begin{table*}[tbh]
\centering
\caption{All measurements taken near Summit Station in 2025 and 2026.}
\label{tab:measurements}
\begin{tabular}{ccccccccc}

\textbf{} &\textbf{site} & \textbf{year} & \textbf{hole comb.} & \textbf{antenna} & \textbf{lowered/raised} & \textbf{strategy} & \textbf{deepest depth}  & \textbf{step size}\\
\hline
\hline
1 & 25 & 2025 & south-east & Vpol & lowered & receiver at \SI{10}{\meter} & \SI{38}{\meter} & \SI{1}{\meter}  \\
2 & 25 & 2025 & south-east  & Vpol & raised & parallel & \SI{38}{\meter} & \SI{1}{\meter} \\
3 & 25 & 2025 & south-east  & Vpol & raised & receiver at \SI{15}{\meter} & \SI{53}{\meter} & \SI{1}{\meter} \\
4 & 25 & 2025 & south-west  & Vpol & lowered & parallel & \SI{38}{\meter} & \SI{1}{\meter} \\
5 & 25 & 2025 & south-west  & Vpol & lowered & offset & \SI{38}{\meter} & \SI{1}{\meter} \\
6 & 25 & 2025 & south-west  & Vpol & raised & parallel & \SI{38}{\meter} & \SI{1}{\meter} \\

\hline
7 & 35 & 2025 & south-east  & Vpol & lowered & parallel & \SI{39}{\meter} & \SI{0.5}{\meter} \\
8 & 35 & 2025 & south-east  & Vpol & raised & parallel & \SI{39}{\meter} & \SI{1}{\meter} \\
9 & 35 & 2025 & south-east  & Hpol & lowered & parallel & \SI{39}{\meter} & \SI{1}{\meter} \\
10 & 35 & 2025 & south-west  & Vpol & raised & parallel & \SI{38}{\meter} & \SI{1}{\meter} \\
11 & 35 & 2025 & -  & Vpol & stationary & through air & - & - \\
\hline
12 & 34 & 2025 & west-south  & Vpol & lowered & parallel & \SI{70}{\meter} & \SI{1}{\meter} \\
13 & 34 & 2025 & west-south  & Vpol & raised & receiver at \SI{15}{\meter} & \SI{70}{\meter} & \SI{1}{\meter} \\
14 & 34 & 2025 & west-east  & Vpol & lowered & parallel & \SI{90}{\meter} & \SI{1}{\meter} \\
15 & 34 & 2026 & west-east  & Vpol & lowered & parallel & \SI{38}{\meter} & \SI{1}{\meter} \\

\end{tabular}
\end{table*}

\subsection{Data Analysis}

\begin{figure}
  \centering
  \includegraphics[height=3.3in]{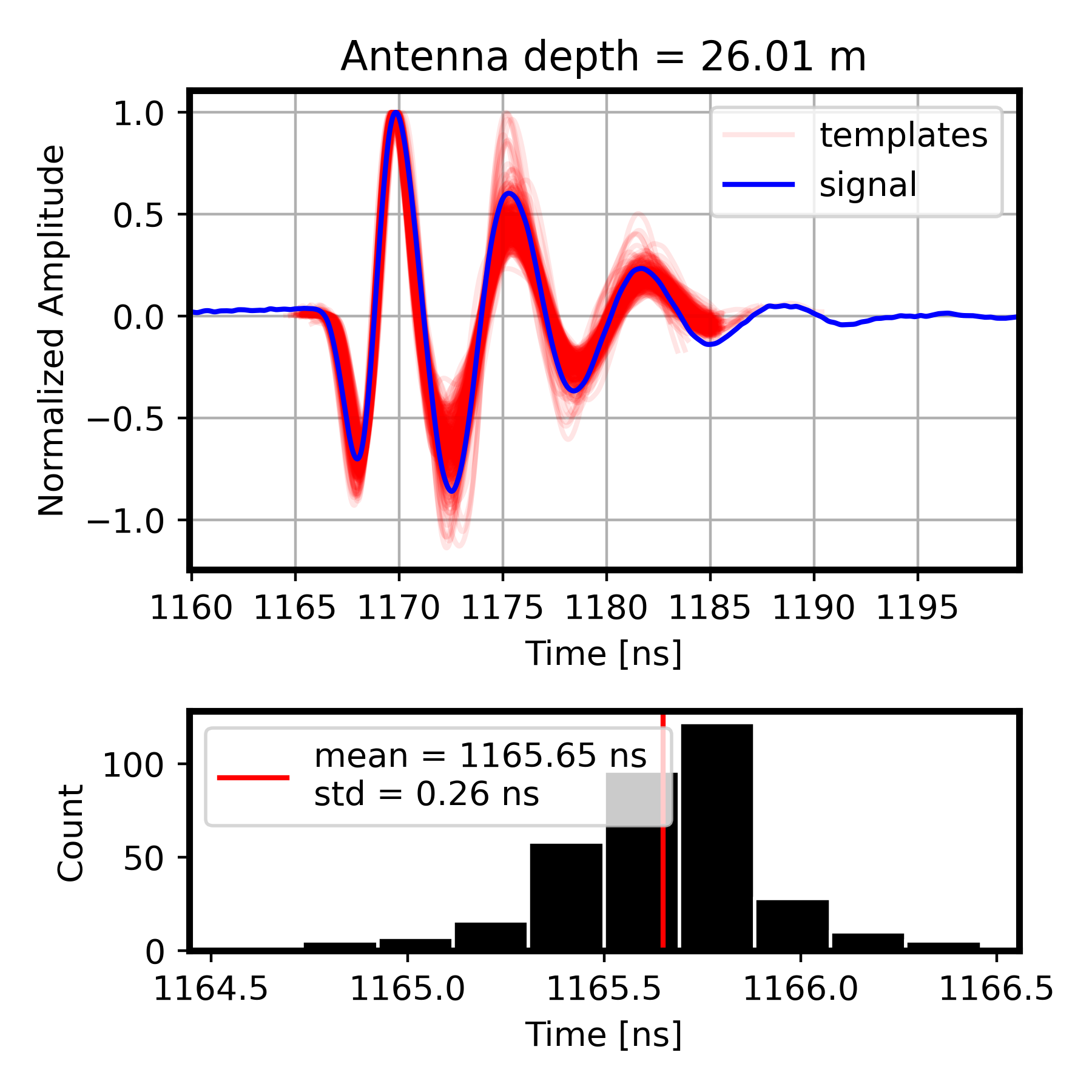}
  \caption{An example of the template matching procedure. All the template are fitted to the signal (top) and the extracted time is used in a histogram (bottom) to estimate the mean and uncertainty on the propagation time of the pulse. After this procedure the all relevant cable delays have to be subtracted to get the through ice propagation time.}
  \label{fig:templtes}
\end{figure}

To measure the refractive index, we determined the through-ice propagation time at each depth for each measurement. As, for the direct pulse, the shape of the received signal is determined by the transfer functions of the antennas, pulse-template matching was applied to find the correct time. Here, cross-correlations were used to find the most likely time offsets between the templates and the signal under investigation. The templates were cut out from the pulse shapes of all measurements, yielding a template library of several hundred pulses. We then correlated every template with every measured signal pulse. This allowed us to extract the mean propagation time for a given signal from all templates; and the standard deviation gave an estimate of time uncertainty $\sigma_{template}$. An example of applying this strategy can be seen in Fig.~\ref{fig:templtes}. The starting time of the templates was calibrated to the through-air measurement using the known refractive index of air. A band-pass filter (\SIrange{40}{500}{\mega\hertz}) was applied to both the signals and the templates to reduce the effect of noise.

\begin{figure}
  \centering
  \includegraphics[height=2.4in]{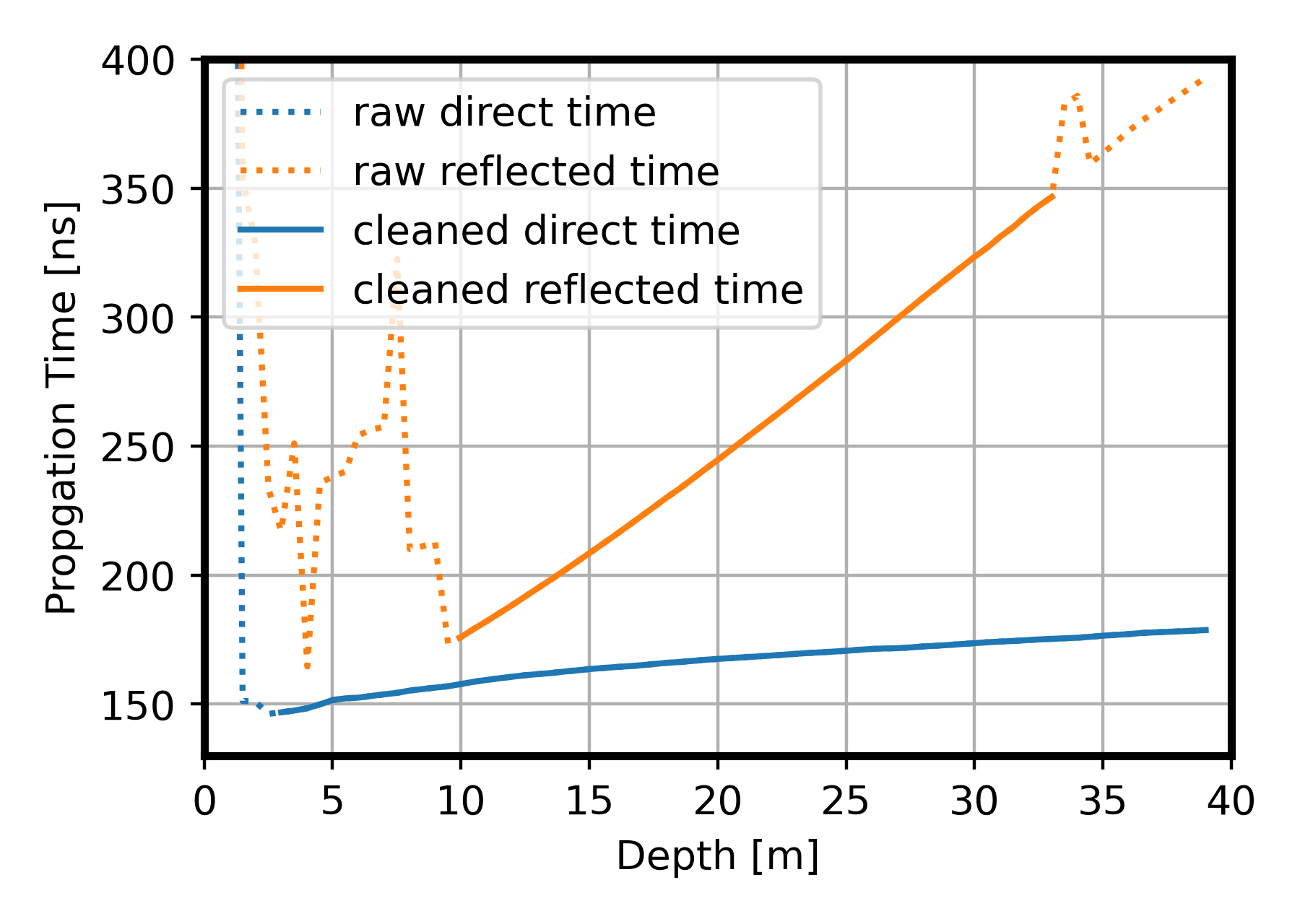}
  \caption{All the extracted propagation times for measurement 7 at site 35. The direct time profile in blue is very closely related to the final refractive index profile, where a simple factor can be used to approximate one from the other. The reflected times in orange rise steeply due to the increased distance. Certain depths (raw data) were excluded from future analysis as the template matching was not possible for these measurements. }
  \label{fig:cleaned}
\end{figure}

In addition to the clearly visible direct pulse, we also determined the time-of-flight of the secondary reflected pulse (cf. Fig.~\ref{fig:example_pulse}). As the reflected pulses appeared with significantly altered pulse shapes (potentially due to reflections and absorptions just below the surface or antenna induced effects), separate templates were extracted and used specifically for the reflected signals. No adequate model was found to explain the large amplitude of the low-frequency content after the first two pulses. However, this artifact did not affect the timing results for the direct or the reflected pulses. Special attention had to be paid to the signals at very shallow depths ($<\SI{10}{\meter}$), since here, the direct and reflected pulses interfered with each other, altering the pulse shapes. In addition, the measurements became noisier due to through-air effects interfering with the recorded pulses. For that reason, we did not consider signals with antenna depths shallower than \SI{3}{\meter} for this study. For antenna depths between \SIrange{3}{10}{\meter}, template matching sometimes misidentified the direct pulse start time due to this interference. Therefore, a time window of \SI{\pm2}{\nano\second} was specified around the start time to extract the correct direct propagation time. For the reflected pulses in this depth range, the pulse starting time was buried in the interference and could not be extracted. For depths larger than \SI{10}{m}, the reflected pulse clearly separates from the direct pulse and its time-of-flight could be determined more reliably. However, for depths exceeding \SI{35}{\meter}, the reflected pulses became so attenuated, due to the longer propagation path, that the time could not be extracted reliably. While most of the measurements were taken with Vpol antennas, the same procedure was applied to the measurement with the Hpol antenna. The signal-to-noise ratio was significantly lower for the Hpol (which has lower gain than the Vpol), only allowing for the extraction of the time-of-flight of the direct pulse. An example of all extracted times of a single measurement can be seen in Fig.~\ref{fig:cleaned}, where the `cleaned' times were then used for future comparisons and fitting procedures.

As the refractive index can have a frequency dependence, we investigated the change in propagation time using different frequency filters. The propagation times were less than 0.1\% different for the frequency bands \SIrange{40}{200}{\mega\hertz} and \SIrange{200}{400}{\mega\hertz}, below the level of estimated uncertainties and therefore the effect was assumed to be negligible. This is consistent with the expectation for the refractive index in this frequency range \citep{BOHLEBER201213}.

\section{Time-Of-Flight Measurements}\label{sec:horizontal}

After extracting all the propagation times from the measurements presented in Tab. \ref{tab:measurements}, we present how the data compare across several variables.

\subsection{Repeated measurements}\label{sec:same_hole}

The measurements 4 \& 6 (see Tab.~\ref{tab:measurements}) at site 25 as well as the measurements 7 \& 8 (see Tab.~\ref{tab:measurements}) at site 35 were the same measurements with the same equipment, repeated while lowering/raising the antennas. This allowed us to estimate the statistical fluctuations of the propagation time ($\sigma_{stat.}$) within all depths of a measurement and add them to the uncertainties from the time extraction ($\sigma_{template}$) via Eq. \ref{eq:total_time}. The differences due to uncertainties in the antenna depth are negligible as they contribute only on the sub-\SI{}{\pico \second} level.

\begin{equation}\label{eq:total_time}
\sigma_{t} = \sqrt{\sigma_{template}^2 + \sigma_{stat.}^2}
\end{equation}

\begin{figure}[!ht]
  \centering
  \includegraphics[height=2.6in]{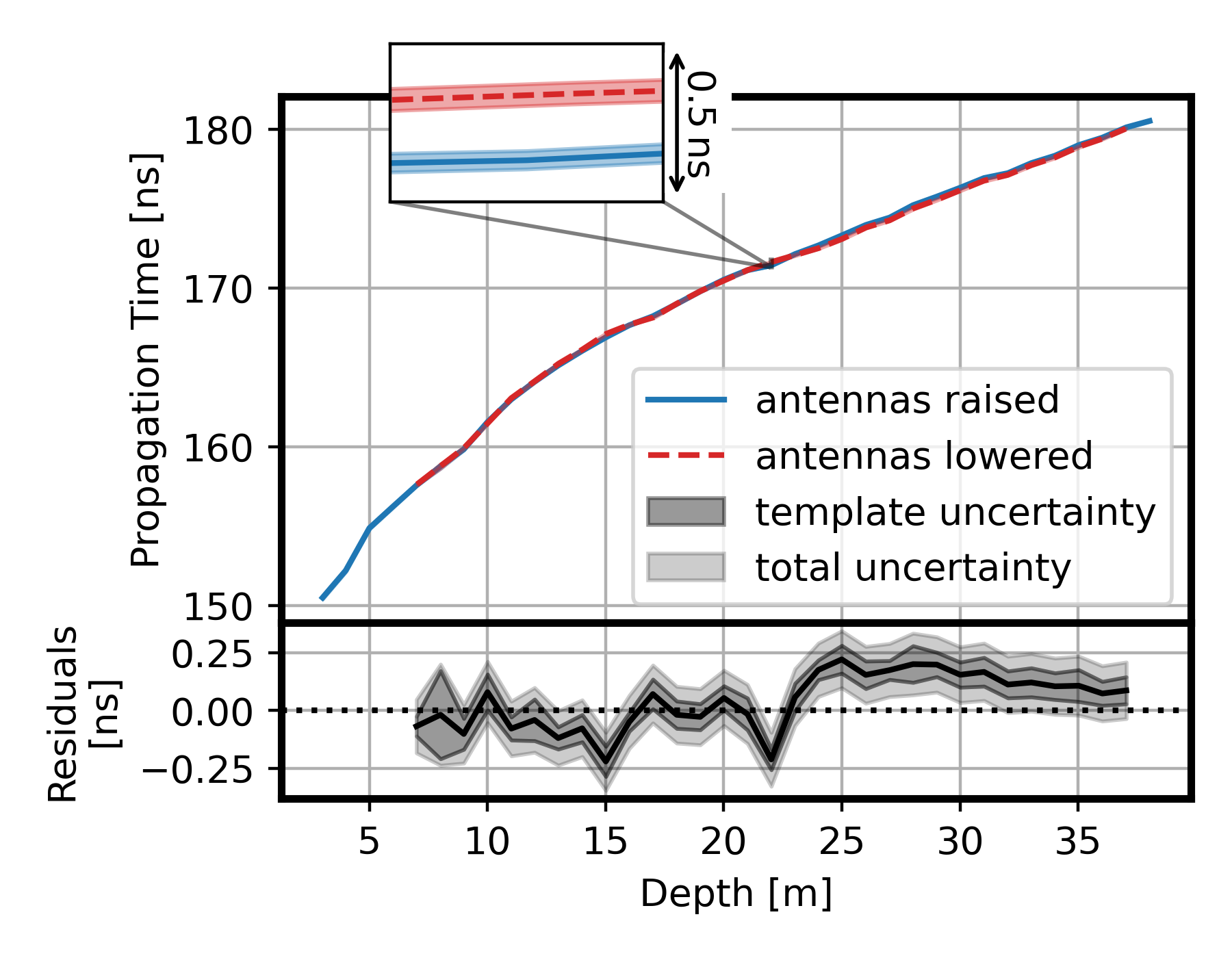}
  \caption{The uncertainty estimation from repeated measurements 4 \& 6 at site 25. The data was taken while the antennas were lowered (red) into the same two holes as they were raised in (blue). The absolute residuals from the two measurements can be seen in black in the plot below. The dark shaded region around the propagation times and their residuals are the timing uncertainties extracted from the template matching ($\sigma_{template}$). The additional light shaded region around the residuals displays the added statistical uncertainty such that $\chi^2_{red} = 1$. Together they return the total timing uncertainty from Eq. \ref{eq:total_time}. This procedure was repeated for the refracted pulses and the measurements 7 \& 8 at site 35.}
  \label{fig:statuncertainties}
\end{figure}

At site 35, the GPS measurements revealed a difference in surface elevation between the two boreholes (\SI{\sim25}{\centi \meter}), whereas no such offset was observed at site 25. This offset was accounted for in the second measurement (Tab. \ref{tab:measurements}, number 8), leading to deviations in the direct comparison, but more accurate data for the parametrization. Because of this offset, we calculated the statistical uncertainties relative to the mean of the residuals instead of \SI{0}{\nano\second}, as for site 25. The results for the comparisons at site 25 can be seen in Fig.~\ref{fig:statuncertainties}, indicating sub-percent level agreement. The residuals were calculated by comparing absolute propagation times when the antennas were at the same depth. Combining the direct propagation times from the two measurements gives a larger spread than the average $\sigma_{template} = \SI{67}{\pico \second}$ uncertainty estimated from the template matching. To further quantify this, we calculate the $\chi^2$ with Eq. \ref{eq:chi^2} and $\chi^2_{red}$ with Eq. \ref{eq:chi^2_red} where $\sum_h$ is the sum over all depths, $\mathrm{dof}$ is the number of data points, $p_f$  the number of free parameters (in this case $p_f = 0$), and $\sigma_{t_{1/2}}$ are the individual uncertainties from the template matching. We then estimated the $\sigma_{stat.}$ term so that $\chi^2_{red}$ equaled 1. This resulted in a value of $\sigma_{stat.} = \SI{76}{\pico\second}$ for the statistical uncertainty of the direct pulses.

\begin{equation}\label{eq:chi^2}
\chi^2 = \sum_h
\frac{\left(t_{1,h}-t_{2,h}\right)^2}
{\sigma_{t_{1,h}}^2+\sigma_{t_{2,h}}^2}
\end{equation}

\begin{equation}\label{eq:chi^2_red}
\chi^2_{red} = \chi^2 / (\mathrm{dof} - p_f)
\end{equation} 

For the reflected pulses, the uncertainties from template matching were already larger than the statistical spread of repeating the measurement with $\chi^2_{red} = 0.5$. Therefore, no additional statistical uncertainty term was added for the reflected measurements. Overall, the measurements appear very stable throughout the full measurement campaign.

\subsection{Measurements with different polarizations}
\label{sec:diff_polarization}

The measurements 8 \& 9 at site 35 were taken immediately after each other. The first measurement uses a Vpol antenna, sensitive to the vertical component of the electric field, and the second uses a Hpol antenna, sensitive to the horizontal component of the electric field. The comparison allows us to investigate how different pulse polarizations are affected by the refractive index profile. 

\begin{figure}
  \centering
  \includegraphics[height=2.4in]{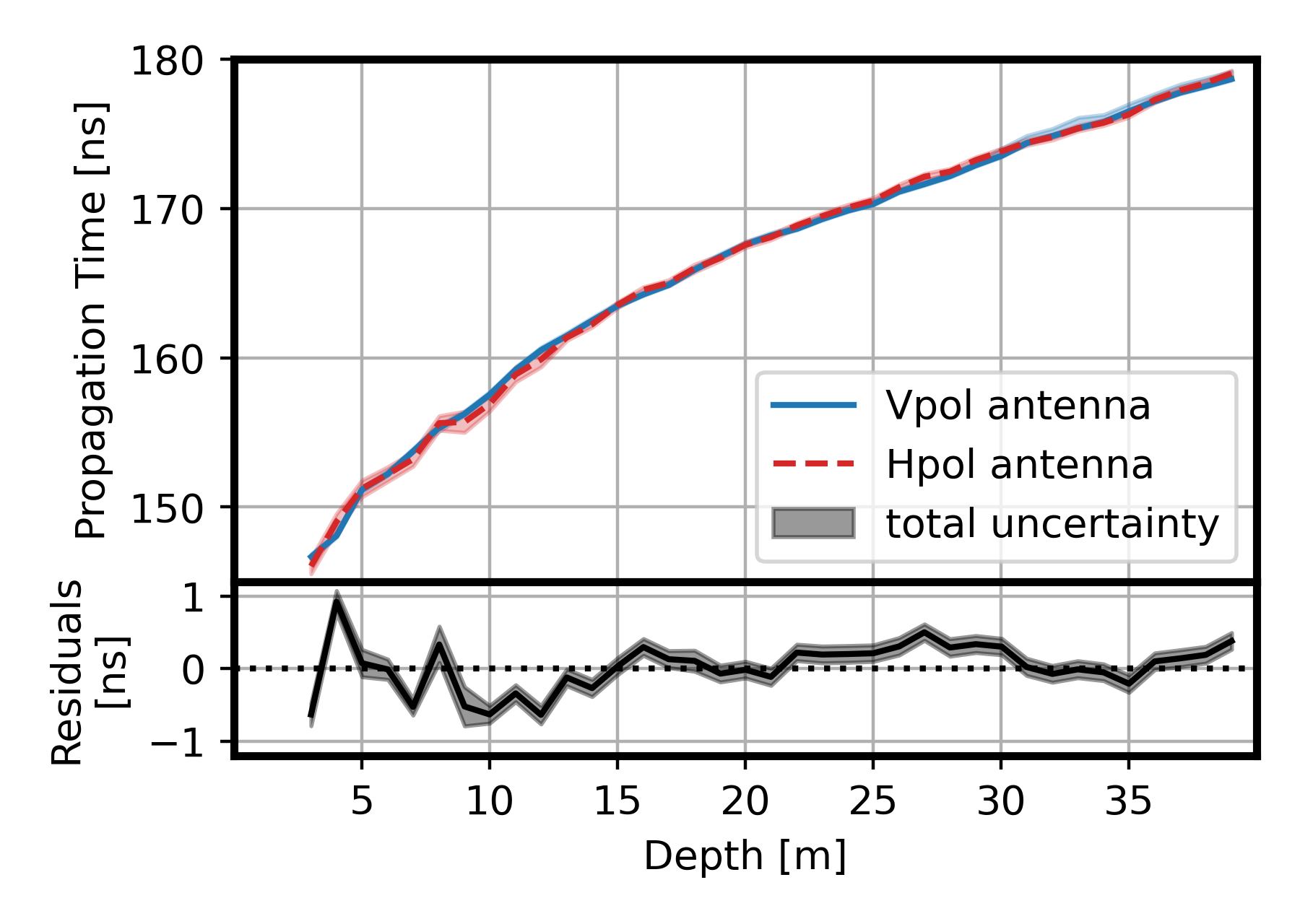}
  \caption{The comparison of propagation times of direct pulses from Vpol and Hpol antennas with their absolute residuals. The scatter was larger in the upper \SI{12}{\meter}, so two additional uncertainty terms were estimated for the Hpol antenna.}
  \label{fig:polarization}
\end{figure}

The propagation times of the direct pulses can be seen in Fig.~\ref{fig:polarization} with their respective residuals. We observe good agreement between both measurements and see no indication of systematic differences in propagation-time measurements depending on the signal polarization. Overall, the residuals are larger than for the Vpol-Vpol comparisons discussed above because the Hpol measurement has increased uncertainties: The Hpol antennas have a significantly lower signal-to-noise ratio (SNR) when compared to the Vpol antennas, resulting in larger uncertainties from the template matching. In addition, only one measurement was taken with the Hpol antenna and, therefore, only the uncertainties from the template matching were available without the possibility to compare it to a second measurement with Hpol antennas at the same location. Furthermore, the templates were calibrated to the through-air pulse which was recorded using a Vpol antenna, which introduce additional uncertainties not accounted for in the uncertainties shown in Fig.~\ref{fig:polarization}. Together, these additional uncertainties resulted in a larger scatter of the propagation times measured by the Hpol antenna. 

To estimate how large the additional uncertainties for the Hpol antenna were, the same method was used as in the previous section. However, as the scatter was significantly bigger at shallow depths, two separate uncertainties were calculated via $\chi^2_{red}$: One for shallow measurements down to \SI{12}{\meter}, and one for deeper measurements below the same depth. For the shallow region an additional uncertainty of \SI{460}{\pico \second} was estimated while \SI{160}{\pico \second} was estimated for the deep region. We conclude that we do not see any indication of polarization-dependent propagation times, which is consistent with our theoretical understanding. Birefringence would introduce polarization-dependent time delays, but the effect is so small that it can be neglected over baselines of a few tens of meters \citep{Heyer2023}.   

\subsection{Measurements in 2025 and 2026}
\label{sec:diff_years}

\begin{figure*}
  \centering
  \includegraphics[height=2.8in]{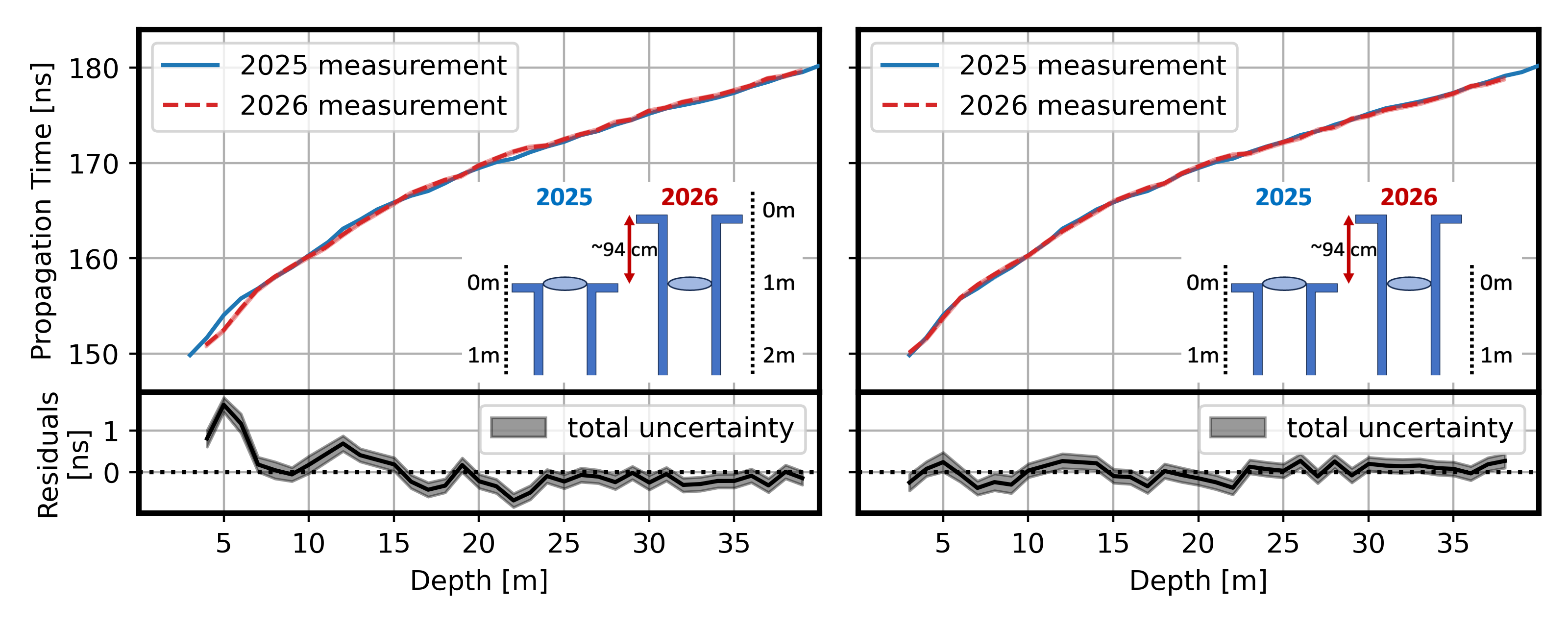}
  \caption{The comparison of propagation times of direct pulses from 2025 and 2026 at the same location with their absolute residuals. The 2026 measurement was shifted on the vertical axis to fit with the 2025 measurement. Left: The snow surface in 2025 is the reference point for the depth for both years. Right: The snow surface in each respective year is the reference point for the depth.}
  \label{fig:2026}
\end{figure*}

The measurements 14 \& 15 were taken with the same Vpol antennas and at the same location in the summer of 2025 and 2026. With a measuring tape we measured \SI{~94}{\centi \meter} of snow accumulation when returning to the site in 2026 (slightly above the average  annual snowfall recorded at Summit Station of \SI{~70}{\centi \meter}). This opened the opportunity to measure the propagation times again, now with an offset of approximately \SI{1}{\meter} and compare the results. However, time constrains in 2026 only allowed us to perform a single measurement without the through-air pulsing for the absolute timing calibration. Therefore, the absolute timing could not be extracted for the 2026 measurement, but a relative timing comparison of the two measurements was still possible.

The comparison can be seen in Fig.~\ref{fig:2026}, where the propagation times of the 2026 campaign were adjusted on the vertical axis such that the mean of the residuals between the two measurements became 0. The left plot compares the two measurements such that a depth of \SI{0}{\meter} refers to the snow surface at the time of the measurement. The right plot compares the two measurements such that a depth of \SI{0}{\meter} refers to the snow surface from 2025. Interestingly, the right plot shows good agreement between the two measurements, with a spread comparable to the statistical uncertainties estimated above. However, small bumps are visible in both plots that, when taking the additional snow accumulation into account, misalign with each other leading to large residuals. This finding challenges the assumption usually held in the UHE-neutrino community that the refractive index is mostly time-independent when using the snow surface as a reference point. However, as the absolute times are unknown and the measurements were only one year apart, further data is needed to quantify how the refractive index profile is impacted by seasonal/annual variations.

\subsection{Measurements at various locations}
\label{sec: hdiff stations}

To compare measurements at different locations and hole combinations, the propagation time ($t$) has to be folded with the distance ($d$) between the holes, which varies slightly from site to site, and the speed of light ($c$). Therefore, we calculate an effective refractive index ($n$) for every measurement point. While Eq. \ref{eq:n_distance} serves as the starting point, several corrections are applied, to make the values as accurate as possible. 

\begin{equation}\label{eq:n_distance}
n = \frac{c \: t}{d}
\end{equation} 

These include a correction factor to estimate the impact of non-horizontal propagation (estimated by comparing the simulated propagation times of horizontal rays and bend ray trajectories for every individual depth) and the through-air propagation for the diameter of the borehole. However, we can calculate the effective refractive index only for the direct pulses in the parallel pulsing measurements. To estimate the uncertainties on the effective refractive index, we combine the measured uncertainties on the propagation time and distance. For the propagation time, the covariance matrix encoding the uncertainty is a diagonal matrix $\mathbf{C}_t$ as the timing uncertainty was derived individually for every data point without significant correlations between the measurements. 

\begin{equation}
\label{eq:cov_time}
\mathbf{C}_t = \mathrm{diag}(\sigma_{t}^2)
\end{equation}

For the covariance matrix of the horizontal distance $\mathbf{C}_D$, two uncertainty terms are combined. The first is the uncertainty on the GPS measurement $\sigma_g = \pm \SI{2}{\centi \meter}$ and the second takes into account that the boreholes are not perfectly straight and can slightly tilt towards or away from each other. For all holes used in this analysis, the tilt was between \SIrange{3}{36}{\centi \meter} tilt over the \SI{100}{ \meter} depths. The increase in uncertainty with depth is described by a random walk and the standard Brownian motion covariance matrix. This allows to take correlations into account such that the tilt at a deeper depth is dependent on the tilt at a more shallow depth. The covariance element of a random walk $C_{rw}(i,j)$ can be described by Eq. \ref{eq:random}, where $\sigma_s$ encodes the amplitude of the tilt, $i/j$ are the indices of the steps during the walk, and the depth of the antenna in the hole is described by $H$. 

\begin{equation}
\label{eq:random}
\mathbf{C}_{rw}(i,j) = \sigma_s^2 \min(H_{i}, H_{j}) 
\end{equation}

An example of calculating $\sigma_s$ can be seen in Eq. \ref{eq:step} for a tilt of \SI{30}{\centi \meter} per \SI{100}{ \meter}.

\begin{equation}
\label{eq:step}
\begin{aligned}
\sigma_{\mathrm{tilt}}(z) &= \sigma_s \sqrt{z}\\
\sigma_s &= 0.03\,\mathrm{m}/\sqrt{\mathrm{m}}\\
\sigma_{\mathrm{tilt}}(100\,\mathrm{m}) &= 0.3\,\mathrm{m}
\end{aligned}
\end{equation}

The individual measurements from all holes used for this analysis were then implemented as different $\sigma_s$ values for their respective covariance matrix. For the covariance matrix of the horizontal distance the uncertainties of two holes ($a$ and $b$) have to be combined (Eq. \ref{eq:cov_distance}).

\begin{equation}
\label{eq:cov_distance}
\mathbf{C}_d(i,j) = \sigma_s^2 \Big[ \min(H_{a, i}, H_{a, j}) + \min(H_{b, i}, H_{b, j}) \Big] + 2 \, \sigma_g^2,
\end{equation}

The first order uncertainty approximation for the covariance matrix of the effective refractive index ($\mathbf{C}_n$) is then done by combining the uncorrelated uncertanties from $\mathbf{C}_t$ and $\mathbf{C}_d$ for both measurements in Eq. \ref{eq:cov_n}. 

\begin{equation}\label{eq:cov_n}
\mathbf{C}_n = \sum_{i=1}^{2} \mathbf{J}_{t_i} \mathbf{C}_{t_i} \mathbf{J}_{t_i}^T + \mathbf{J}_{d_i} \mathbf{C}_{d_i}  \mathbf{J}_{d_i} ^T
\end{equation}

To test the consistency between two measurements the $\chi^2$ and $\chi^2_{red}$ are calculated with Eq. \ref{eq:chi^2_n}.

\begin{equation}\label{eq:chi^2_n}
\chi^2 = (\mathbf{n_1} - \mathbf{n_2})^\mathrm{T} \:\mathbf{C}_{n_{1,2}}^{-1} \: (\mathbf{n_1} - \mathbf{n_2})
\end{equation}

\begin{figure}[tbp]
  \centering
  \includegraphics[height=3.3in]{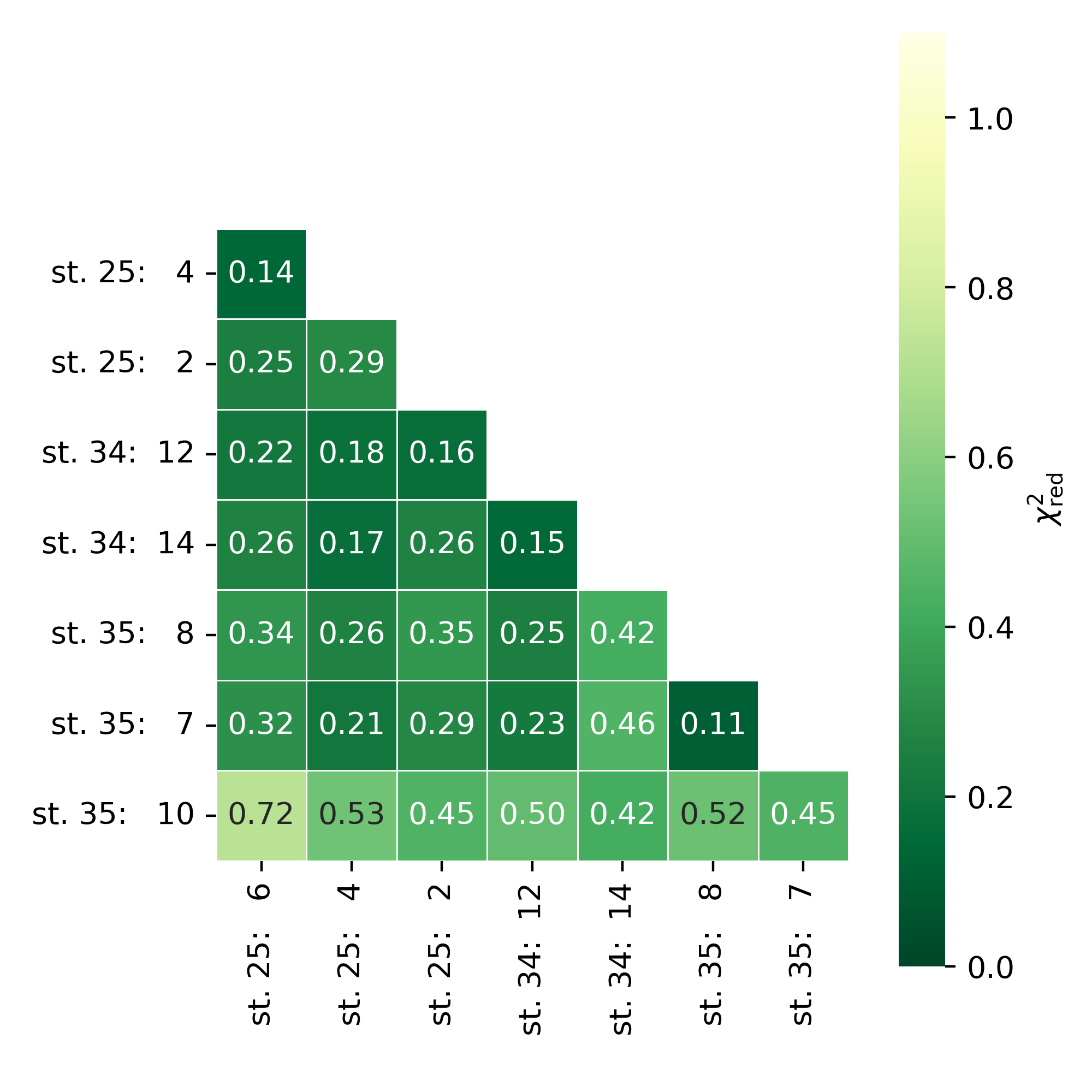}
  \caption{The $\chi^2_{red}$ values of all direct signals of measurements using Vpol antennas and parallel pulsing in 2025. The axis labels show the site and measurement according to Tab. \ref{tab:measurements}.}
  \label{fig:triangle}
\end{figure}

The $\chi^2_{red}$ values from all parallel pulsing measurement combinations are displayed in Fig.~\ref{fig:triangle}. As the values are well below one, all measurements are compatible with each other within their uncertainties. The measurement 10 showed the largest $\chi^2_{red}$ value at 0.72, which still indicates compatibility. Having all $\chi^2_{red}$ values below one indicates overestimated uncertainties, potentially in the hole-tilt uncertainties, which contribute most to the uncertainty in the effective refractive index.

\subsection{Measurements and density-based refractive index models}\label{sec:diff_locations}

\begin{figure*}[tbp]
  \centering
  \includegraphics[height=3.3in]{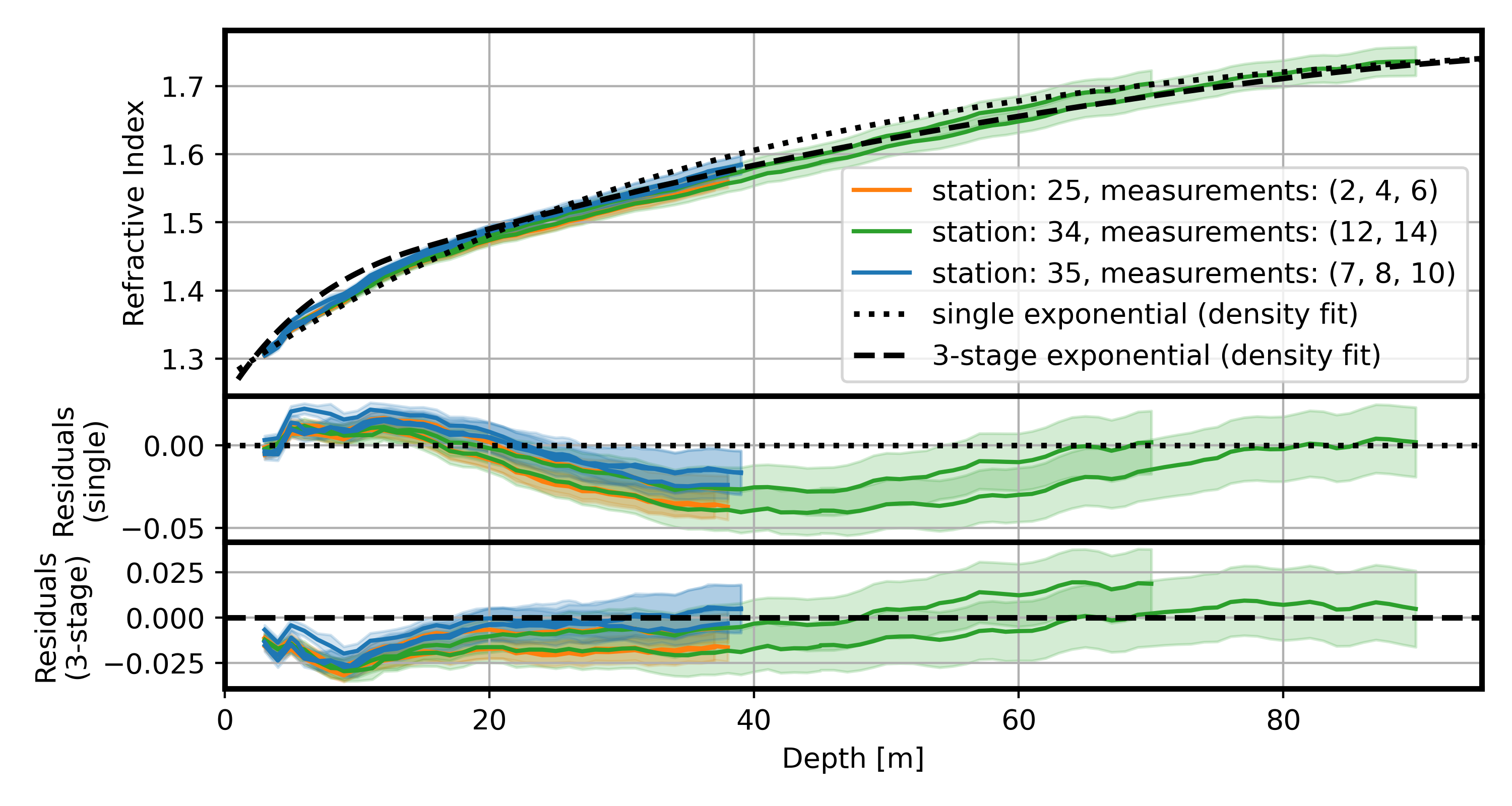}
  \caption{Effective refractive index for all parallel pulsing measurements from 2025 with uncertainties. For comparison the density based models are shown using Eq. \ref{eq:simple} and Eq. \ref{eq:3stage} with the parameters from Tab. \ref{tab:uncertainties}.}
  \label{fig:all_drops}
\end{figure*}

The data from all parallel pulsing measurements are shown in Fig.~\ref{fig:all_drops}. Included in the same plot are the currently used density-based firn refractive index models (single exponential and 3-stage exponential). We observe that the single exponential model does not adequately describe the data. Furthermore, there is a small offset between the data and the model, indicating that a better parametrization might be possible, even within the constraints of the single exponential function. For the 3-stage exponential, the model shape follows the data much better, but deviations remain for depths above \SI{20}{ \meter}. While the models shown in Fig.~\ref{fig:all_drops} use \citep{KOVACS1995245} to convert density to refractive index, the conversion in \citep{LOOYENGA1965401} may better explain the small offset at shallow depths. These findings indicate that while the 3-stage exponential model describes the data better than the single exponential, new parameterizations are needed to capture the measured data. Furthermore, the systematically lower refractive index at shallow depths, hints at a difference to the linear relationship between the refractive index and the density.

\section{Refractive Index Model}\label{sec:models}

To use the gathered data in simulation and data analyses of in-ice radio neutrino detectors, a parametrized refractive index model is required. The functions in Eq.~\ref{eq:simple} and Eq.~\ref{eq:3stage} are natural candidates. In addition to the best-fit values of the parameters, the new data allow us to extract uncertainties on these parameters as well as the correlations between them. This additional information is, for example, useful in detector calibration studies where the uncertainties on the antenna locations strongly depend on the ice model parameter uncertainties and their correlations. This information was previously unavailable, as no available density measurements had associated uncertainties.

Fitting the parameters to the data was done in a 2-stage approach. First, the `simple' fit used the approximate refractive index values ($n_{data}$), shown in Fig.~\ref{fig:all_drops}, with uncertainties ($\mathbf{C}_n$), to fit the refractive index parameterizations ($n_{model}$) from Eq.~\ref{eq:simple} or Eq.~\ref{eq:3stage} with a $\chi^2$-fit (Eq. \ref{eq:simple_fit}). 

\begin{equation}\label{eq:simple_fit}
\chi^2 = (\mathbf{n_{data}} - \mathbf{n_{model}})^\mathrm{T} \:\mathbf{C}_n^{-1} \: (\mathbf{n_{data}} - \mathbf{n_{model}})
\end{equation}

However, as described in the previous section, the approximations made to convert the measured times to refractive index values limit the accuracy. Furthermore, this only allows for the parallel pulsing measurements to be included in the fit, neglecting the additional information from the fixed-receiver and offset pulsing (the reflected pulse times were excluded from the fitting procedure due to the altered pulse shape introducing unknown uncertainties). To address this, a second, `global' fit was performed, including all the available, well-calibrated data with absolute timing. The results from the `simple' fits were used as a starting point of the minimization. To do this, the $\chi^2$-function was extended (Eq. \ref{eq:chi2_full}) to use the raw data (times $\mathbf{T}$, horizontal distance $\mathbf{D}$, vertical depth of antenna a and b $\mathbf{H_{a/b}}$, and prior knowledge of the bulk-ice refractive index ($\mathbf{P}$). In addition to the ice model parameters of interest $M = [A, B, \dots]$, the simulated propagation time $\mathbf{T}^{\mathrm{sim}}$ depends on the nuisance parameters (notated with a $\lambda$). These values are allowed to vary during the fit within their respective uncertainties to best describe the data. For the single exponential model $M = [A = \mathbf{P}^\lambda, B, C]$ and for the 3-stage-exponential model $M = [A_1, A_2, A_3 = \mathbf{P}^\lambda, B_1, C_1]$. During the minimization procedure, the ice models were continuously updated with the best set of nuisance parameters, and new times were simulated for that ice model parametrization, which were then compared to the measured times. To efficiently run the propagation time simulations, NuRadioMC \citep{NuRadioMC} was used with the multilayer analytic ray tracing module \citep{Warnhofer}. For shallow depths, the refractive index changes very quickly, and the radio propagation in ice is potentially better described by wave optics rather than the ray-optics used in NuRadioMC. To investigate this, we ran finite-difference time-domain (FDTD) simulations using the Meep package \citep{meep} for selected geometries similar to our measurements.  The results showed that the ray-tracing approximation is valid and there is no depth-dependence discrepancy.

\begin{equation}\label{eq:chi2_full}
\begin{alignedat}{2}
\chi^2 ={} \:\:\;\;& (\mathbf{T} - \mathbf{T}^{\mathrm{sim}})^\mathrm{T} & \mathbf{C}_t^{-1} & (\mathbf{T} - \mathbf{T}^{\mathrm{sim}}) \\
+ &(\mathbf{D} - \mathbf{D}^\lambda)^\mathrm{T} & \mathbf{C}_d^{-1} & (\mathbf{D} - \mathbf{D}^\lambda) \\
+ &(\mathbf{H_a} - \mathbf{H_a}^\lambda)^\mathrm{T} & \mathbf{C}_{H_a}^{-1} & (\mathbf{H_a} - \mathbf{H_a}^\lambda) \\
+ &(\mathbf{H_b} - \mathbf{H_b}^\lambda)^\mathrm{T} & \mathbf{C}_{H_b}^{-1} & (\mathbf{H_b} - \mathbf{H_b}^\lambda) \\
+ &(\mathbf{P} - \mathbf{P}^\lambda)^\mathrm{T} & \mathbf{C}_P^{-1} & (\mathbf{P} - \mathbf{P}^\lambda)
\end{alignedat}
\end{equation}

\begin{equation}
\mathbf{T}^{\mathrm{sim}} = \mathbf{T}^{\mathrm{sim}}(\mathbf{D}^\lambda, \mathbf{H_a}^\lambda, \mathbf{H_b}^\lambda, \mathbf{P}^\lambda, M = [A, B, \dots])
\end{equation}

The remaining task before running the fit is to correctly describe the covariance matrices for each of these terms. For the times and horizontal distances the same covariances were used as in the previous section (Eq. \ref{eq:cov_time} and Eq. \ref{eq:cov_distance}).

The covariance matrices for the vertical positions are diagonal matrices due to the uncorrelated nature of their individual measured positions. For the prior  of the bulk ice refractive index the covariance matrix is only the single uncertainty value of the previous measurement.

\begin{equation}
\mathbf{C}_{H_{a/b}} = \mathrm{diag}(\sigma_{\mathrm{H_{a/b}},i}^2)
\end{equation}

\begin{equation}
\mathbf{C}_P = \mathrm{diag}(\sigma_{P}^2)
\end{equation}

As the number of nuisance parameters is roughly three times the number of measuring points, it was a significant computation effort to perform this minimization for the two ice models. This was especially true since faster convergence was achieved when using the calculated gradients during the optimization. For those reasons the gradient calculations were parallelized to several CPUs, the $\chi^2$-terms were normalized, and the L-BFGS-B algorithm was used for stable convergence.

\begin{table}
\centering
\caption{Global fit parameters with uncertainties.}
\label{tab:uncertainties}
\begin{tabular}{cccc}
\multicolumn{4}{c}{\textbf{Single Exponential}} \\
\hline
\textbf{} & \makecell{\textbf{Previous}\\ \textbf{Density Fit}} & \textbf{Global Fit} & \makecell{\textbf{Global Fit}\\ \textbf{Uncertainty}} \\
\hline
\hline
$A$             & 1.78   & 1.785    & 0.005  \\
$B$             & 0.484 & 0.486    & 0.005  \\
$C$             & 42.30  & 45.8    & 0.9  \\
                &  &       &       \\
                
\multicolumn{4}{c}{\textbf{3-Stage Exponential}} \\
\hline
\textbf{} & \makecell{\textbf{Previous}\\ \textbf{Density Fit}} & \textbf{Global Fit} & \makecell{\textbf{Global Fit}\\ \textbf{Uncertainty}} \\
\hline
\hline
$A_1$               & 1.529    & 1.540 & 0.006   \\
$A_2$               & 1.838    & 1.84 & 0.03   \\
$A_3$               & 1.778    & 1.781 & 0.006   \\
$B_1$               & 0.2855   & 0.275 & 0.005   \\
$C_1$               & 12.25    & 15.0 & 0.6   \\

\end{tabular}
\end{table}

The results from fitting the two ice models are reported in table \ref{tab:uncertainties} and the full covariance description is reported in Eq.~\ref{eq:simple_cov} and  Eq.~\ref{eq:3stage_cov}.

\begin{equation}
\label{eq:simple_cov}
\begin{alignedat}{2}
&\mathbf{C}_{\boldsymbol{single}} =
\begin{pmatrix}
\sigma_{A}^2    & C_{AB}        & C_{AC} \\
                & \sigma_{B}^2  & C_{BC} \\
                &               & \sigma_{C}^2 
\end{pmatrix}\\
&=
{\setlength{\arraycolsep}{5pt}
\left(
\begin{array}{r@{}lr@{}lr@{}l}
  2.99  & \text{e-5}    & 2.91  & \text{e-5}    & 4.20      & \text{e-3}    \\
        &               & 2.96  & \text{e-5}    & 3.92      & \text{e-3}    \\
        &               &       &               & 8.44      & \text{e-1}             
\end{array}
\right)}
\end{alignedat}
\end{equation}

\begin{equation}
\label{eq:3stage_cov}
\begin{alignedat}{2}
&\mathbf{C}_{\boldsymbol{3stage}} =
\begin{pmatrix}
\sigma_{A_1}^2  & C_{A_1A_2}        & C_{A_1A_3}        & C_{A_1B_1}        & C_{A_1C_1}\\
                & \sigma_{A_2}^2    & C_{A_2A_3}        & C_{A_2B_1}        & C_{A_2C_1}\\
                &                   & \sigma_{A_3}^2    & C_{A_3B_1}        & C_{A_3C_1}\\
                &                   &                   & \sigma_{B_1}^2    & C_{B_1C_1}\\
                &                   &                   &                   & \sigma_{C_1}^2
\end{pmatrix}\\
&=
{\setlength{\arraycolsep}{2pt}
\left(
\begin{array}{r@{}lr@{}lr@{}lr@{}lr@{}l}
  3.25  & \text{e-5}    & -1.09 & \text{e-4}    & 1.01      & \text{e-7}    & 2.97      &   \text{e-5}  & 2.99      & \text{e-3}      \\
        &               & 8.16  & \text{e-4}    & -6.48     & \text{e-7}    & -1.03     &   \text{e-4}  & -8.65     & \text{e-3}      \\
        &               &       &               & 3.60      & \text{e-5}    & 9.61      &   \text{e-8}  & 7.72      & \text{e-6}     \\
        &               &       &               &           &               & 2.84      &   \text{e-5}  & 2.67      & \text{e-3}      \\
        &               &       &               &           &               &           &               & 3.22      & \text{e-1}     
\end{array}
\right)}
\end{alignedat}
\end{equation}

\begin{figure}
  \centering
  \includegraphics[height=2.4in]{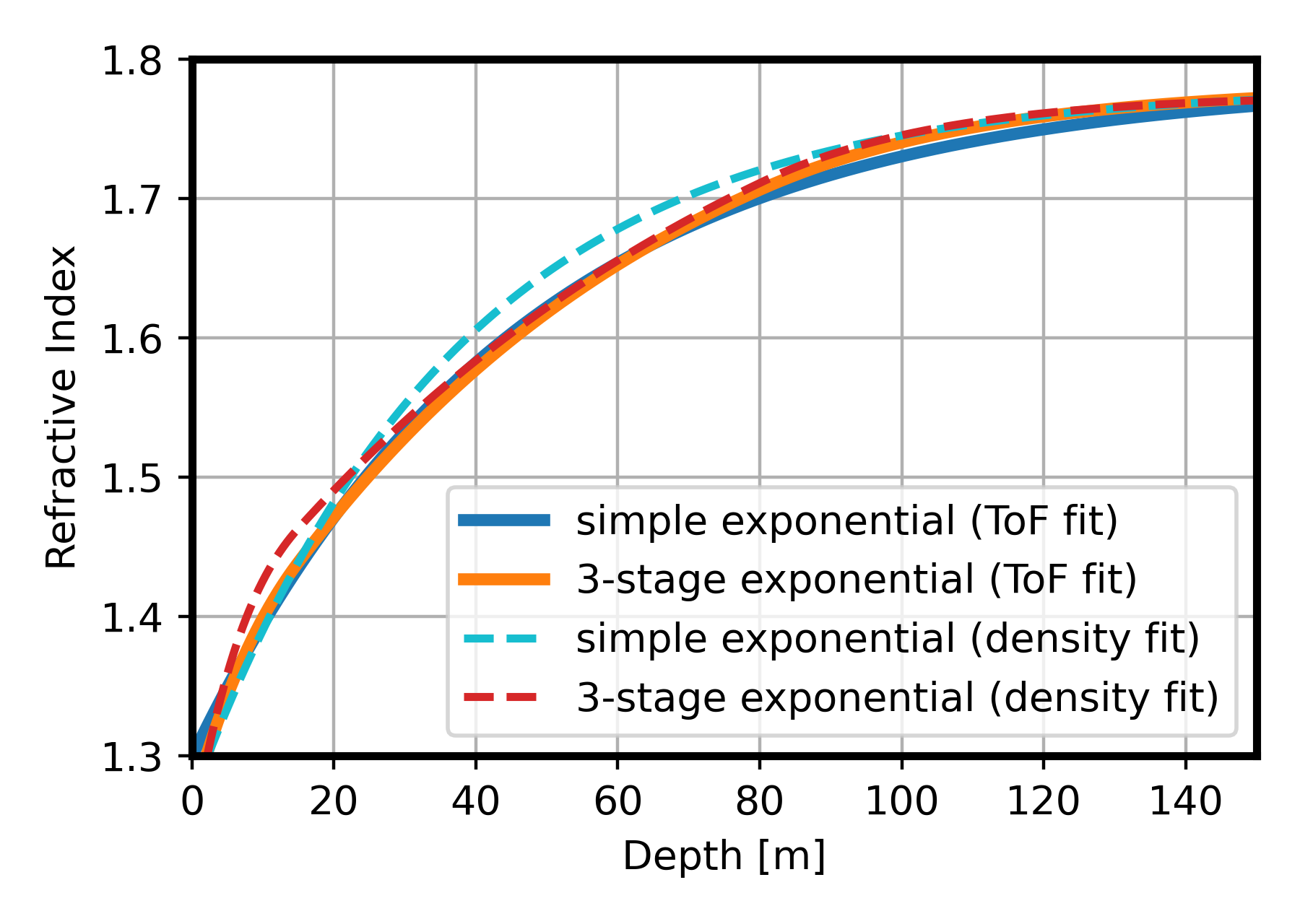}
  \caption{The new ice model parameterizations (solid) compared to the previous density-based parametrization (dashed). The single exponential ice models use Eq. \ref{eq:simple} while the 3-stage exponential models use Eq. \ref{eq:3stage}}
  \label{fig:final_fits}
\end{figure}

 The covariance matrices and therefore the uncertainties were calculated with Eq.~\ref{eq:uncertainties} using the Jacobian $\mathbf{J}$ with respect to all fitted parameters $\theta$ and the full covariance matrix, quantifying all measured uncertainties $\mathbf{C}_{full}$. For a smaller dataset, the approximated covariance matrix was compared to the inverse of the Hessian matrix for the negative-log-likelihood landscape at the best-fit point and deviations for the estimated uncertainties were below 2\%. The resulting parametrized ice models can be seen in Fig.~\ref{fig:final_fits} where they are compared to the density based models.

\begin{equation}\label{eq:uncertainties}
\begin{aligned}
\mathbf{\theta} &=
\begin{pmatrix}
\mathbf{M} &
\mathbf{D}^{\lambda} &
\mathbf{H}_a^{\lambda} &
\mathbf{H}_b^{\lambda} &
\mathbf{P}^{\lambda}
\end{pmatrix}^{\mathsf T}\\
\mathbf{J} &=
\frac{\partial}{\partial \boldsymbol{\theta}^{\mathsf T}}
\begin{pmatrix}
\mathbf{T}^{\mathrm{sim}} &
\mathbf{D}^{\lambda} &
\mathbf{H}_a^{\lambda} &
\mathbf{H}_b^{\lambda} &
\mathbf{P}^{\lambda}
\end{pmatrix}^{\mathsf T},
\\
\mathbf{C}_{full} &= \
\mathrm{blockdiag}( 
\mathbf{C}_T, \mathbf{C}_D, \mathbf{C}_{H_a}, \mathbf{C}_{H_b}, \mathbf{C}_P) \\
\mathbf{C}_\mathbf{\theta} &= (\:\mathbf{J}^T \:\mathbf{C}_{full}^{-1} \:\mathbf{J}\:)^{-1}
\end{aligned}
\end{equation}

\section{Refractive Index - Density Relation}\label{sec:density}

\begin{figure}[!ht]
  \centering
  \includegraphics[height=3.3in]{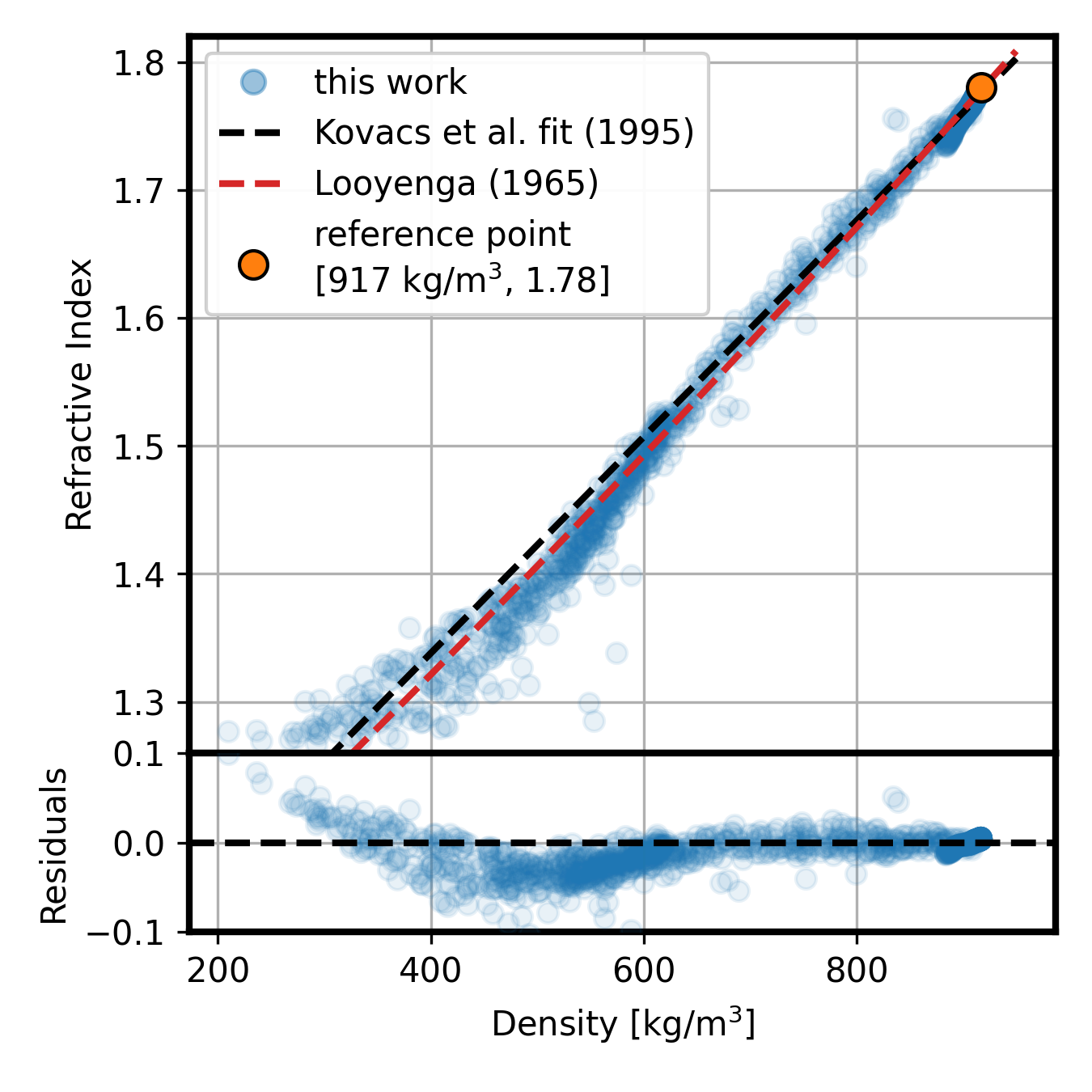}
  \caption{A comparison of the density data and the refractive index data parametrized through Tab. \ref{tab:uncertainties}. The blue dots are density data points from \cite{Hawley_Morris_McConnell_2008,gisp2,sandy,Patterson2026} where the refractive index is calculated from Eq. \ref{eq:3stage} and the parameters from Tab. \ref{tab:uncertainties}. The black dashed line shows the Eq. \ref{eq:Schytt} with the parametrization from \citep{KOVACS1995245}. The red dashed line shows the effective refractive index model from \citep{LOOYENGA1965401}. Residuals to \citep{KOVACS1995245} are indicated below the main plot.}
  \label{fig:density}
\end{figure}

As the measurements and parameterizations presented here only relied on the time-of-flight method, they are independent of the previously measured ice density. This allows us to compare the new data to the density data and verify the expected relation given by Eq.~\ref{eq:Schytt}. This comparison is shown in Fig.~\ref{fig:density}. Here, the refractive index was calculated from the density data as a function of depth from \citep{Hawley_Morris_McConnell_2008,gisp2,sandy,Patterson2026} by using the parameterization from Eq. \ref{eq:3stage} and the parameters from Tab. \ref{tab:uncertainties}. The resulting data points can then be compared to Eq. \ref{eq:Schytt} with $s_\rho = 0.845$. A linear fit to the new data yields a best fit value of $s_\rho = 0.835$. However, there are non-linear features visible, especially in the density region between \SIrange{400}{650}{\kilo \gram \per \cubic \meter} the refractive index is lower than expected for a linear relation. This is the same effect as visible in Fig.~\ref{fig:all_drops} between \SIrange{5}{20}{\meter} depth.

Trying to quantify this non-linearity with a Gaussian correction term to the linear relation from Eq. \ref{eq:Schytt} yields a mean of \SI{511}{\kilo \gram \per \cubic \meter} with an amplitude of $-$0.04, and a standard deviation of  \SI{72}{\kilo \gram \per \cubic \meter}. However, we do not wish to imply that adding the Gaussian term is motivated by an underlying physical law, it merely constitutes a mathematical parameterization of our measurements. There are several reasons why there can be a mismatch between the two datasets. It has to be pointed out that what is labeled with `density derived data' is data collected from various sources, measured at different locations, and several years apart. There are systematic difference between these datasets that are of similar magnitude as the deviations we see. Furthermore, several of the measurements were taken within the proximity of Summit Station itself. The heavy machinery used around the station can potentially increase the density of the firn with respect to regions unaffected by human intervention. For a precise measurement of the relation between density and refractive index, ice cores from the same locations as time-of-flight measurements should be evaluated.

\section{Conclusion}\label{sec:conclusion}

Precise measurements of the refractive index profile of the firn is of crucial importance for in-ice radio-based neutrino experiments such as RNO-G. It impacts the sensitivity to the cosmic neutrino flux as well as the reconstruction of the detected neutrinos, where uncertainties on the refractive index profile are the leading source of systematic uncertainty.

In this article, we presented a new measurement of the depth-dependent refractive index profile near Summit Station in Greenland, taken in July 2025 and 2026. By co-lowering antennas into two adjacent boreholes and measuring the time-of-flight of radio pulses between them, we directly determined the refractive-index profile. Repeated measurements at different sites, using different antennas, and after one year of snow accumulation give insight into how consistent the measurement is over these variables. While the data suggests that the refractive index is consistent over various locations separated by several kilometers, more data is needed to properly evaluate the evolution of the refractive index profile with time. 

From the measurements, we derived two parameterizations of the refractive-index profile, including uncertainties and their correlations for the first time, which can be incorporated into future simulations. Finally, we correlated our measured refractive-index profile with previously published density profiles from Summit Station. While earlier studies reported a linear relationship, our measurements indicate nonlinear features at densities below \SI{600}{kg/m^3}. Further investigations are needed to resolve this point and to quantify the evolution of the refractive index over longer periods of time.

\section{Acknowledgments} 

\noindent
We are thankful to the support staff at Summit Station for making RNO-G possible. We also acknowledge our colleagues from the British Antarctic Survey for building and operating the BigRAID drill for our project.

\noindent We would like to acknowledge our home institutions and funding agencies for supporting the RNO-G work; in particular the Belgian Funds for Scientific Research (FRS-FNRS and FWO) and the FWO programme for International Research Infrastructure (IRI), the National Science Foundation (NSF Award IDs 2411590, 2514262, 2514201, 2514208, 2514206, and collaborative awards 2310122 through 2310129), and the IceCube EPSCoR Initiative (Award ID 2019597), the Helmholtz Association, the German Research Foundation (DFG, Grant 556092823), the Swedish Research Council (VR, Grant 2023-00156), the University of Chicago Research Computing Center, and the European Union under the European Unions Horizon 2020 research and innovation programme (ERC, Pro-RNO-G No 101115122 and NuRadioOpt No 101116890).

\bibliography{igsrefs}   
\bibliographystyle{igs}  

\end{document}